\documentclass[aps,prd,10pt,twocolumn,superscriptaddress,nofootinbib]{revtex4-1}
\usepackage{graphicx}
\usepackage{dcolumn}
\usepackage{bm}
\usepackage[normalem]{ulem} 
\usepackage[dvipsnames]{xcolor} 
\usepackage{mathrsfs}
\usepackage[utf8]{inputenc}
\usepackage{mathtools}
\usepackage{amsmath}
\usepackage{amssymb}
\usepackage{booktabs}

\usepackage{hyperref}
\hypersetup{colorlinks=true,        
linkcolor=blue,         
citecolor=cyan,         
}
\usepackage{url}

\begin{document}
\date{\today}

\title{X-ray Spectropolarimetry of Black Hole Accretion Discs with Returning Radiation: Tests of the Kerr Hypothesis}

\author{Odil~Yunusov}
\affiliation{Center for Astronomy and Astrophysics, Department of Physics, Fudan University, Shanghai 200438, China}

\author{Honghui~Liu}
\affiliation{Institut f\"ur Astronomie und Astrophysik, Eberhard-Karls Universit\"at T\"ubingen, D-72076 T\"ubingen, Germany}

\author{Cosimo~Bambi}
\email{bambi@fudan.edu.cn}
\affiliation{Center for Astronomy and Astrophysics, Department of Physics, Fudan University, Shanghai 200438, China}
\affiliation{Institute for Advanced Studies, New Uzbekistan University, Tashkent 100007, Uzbekistan}

\author{Temurbek~Mirzayev}
\affiliation{Institute for Advanced Studies, New Uzbekistan University, Tashkent 100007, Uzbekistan}
\affiliation{Center for Astronomy and Astrophysics, Department of Physics, Fudan University, Shanghai 200438, China}
\affiliation{Ulugh Beg Astronomical Institute, Uzbekistan Academy of Sciences, Tashkent 100052, Uzbekistan}

\author{Askar~Abdikamalov}
\affiliation{School of Humanities, Natural and Social Sciences, New Uzbekistan University, Tashkent 100001, Uzbekistan}
\affiliation{Ulugh Beg Astronomical Institute, Uzbekistan Academy of Sciences, Tashkent 100052, Uzbekistan}

\author{Qing-Chang~Zhao}
\affiliation{State Key Laboratory of Particle Astrophysics, Institute of High Energy Physics, Chinese Academy of Sciences, Beijing 100049, China}
\affiliation{University of Chinese Academy of Sciences, Chinese Academy of Sciences, Beijing 100049, China}

\begin{abstract}
We extend the relativistic X-ray spectral model \texttt{ziji} to calculate the polarization of direct and returning thermal radiation from black hole accretion discs. We validate the extended model against independent calculations in the Kerr spacetime and apply it to the Johannsen metric. We investigate the effects of spacetime deformations on the observed spectra and polarization signatures for different black hole spins and disc inclinations, fixing the luminosity at 10\% of the Eddington limit. For the configurations considered, the differences between Kerr and Johannsen predictions grow with spin. At $a_*=0.99$ the normalized intensity spectra and the polarization both change substantially with $\alpha_{13}$, while at lower spins the differences appear mainly in the polarization. We then fit the soft-state IXPE Stokes spectra of GRS~1739$-$278 with a spectropolarimetric table model. In the Kerr limit we recover the high spin and moderate inclination found with \texttt{kynbbrr} for the same observations. Allowing the Johannsen deformation $\alpha_{13}$ to vary broadens the range of allowed spins towards lower values, while the fits continue to favour rapid rotation and remain consistent with Kerr.
\end{abstract}

\maketitle

\section{Introduction}

General relativity (GR) has passed precise tests in the Solar System and with relativistic binary pulsars \cite{Bertotti2003,Will:2014,Kramer2021}. Black holes (BHs) extend these tests to the strong-field regime. Gravitational waves from compact-binary mergers probe the dynamics of merging BHs~\cite{LIGO2016Tests,Yunes:2016jcc,LIGOScientific:2021sio,Das:2025riq,Das:2026zyt}, and the Event Horizon Telescope has resolved horizon-scale emission around M87$^*$ and Sagittarius A$^*$~\cite{EHT2019M87,EventHorizonTelescope:2020qrl,EHT2022SgrA,EventHorizonTelescope:2022xqj,Vagnozzi:2022moj}. X-ray observations of accreting BHs offer a complementary probe~\cite{Cao:2017kdq,Tripathi:2018lhx,Tripathi:2020yts,Tripathi:2020qco}. Spectra and polarization from the inner accretion flow carry information about the motion of the emitting gas, light bending, and the propagation of polarization through curved spacetime \cite{Bambi2017Review,Bambi:2017khi}.

Tests of the Kerr hypothesis with electromagnetic observations can use BH solutions in specific theories of gravity (theory-specific approach) or parametrized metrics that admit Kerr as a special case (agnostic approach). The Johannsen metric provides an example of the latter strategy~\cite{Johannsen2013}. In X-ray astronomy, continuum fitting uses the thermal spectrum of the disc \cite{Zhang1997,McClintock2014}, while relativistic reflection spectroscopy uses the distortion of spectral features formed when the disc is irradiated \cite{Fabian1989,Reynolds2014,Bambi:2020jpe}. Both methods have been extended to non-Kerr spacetimes through models such as \texttt{nkbb}~\cite{Zhou2019} and \texttt{relxill\_nk}~\cite{Bambi2017Reflection,Abdikamalov2019,Abdikamalov:2020oci}. The inferred spacetime depends on how well the observations separate the effects of spin, deformation, and the accretion flow. In particular, different combinations of spin and deformation can yield similar inner disc radii and similar thermal continua~\cite{BambiBarausse2011,Liu2015,Hoormann2016}.

X-ray polarimetry supplies two further observables: the degree and angle of linear polarization as functions of energy. In a scattering-dominated disc atmosphere, the emission angle sets the local polarization. As photons travel to the observer, relativistic beaming and light bending change the weights of the different emitting regions, and parallel transport changes the orientation measured on the sky. The strength of these effects varies across the disc. Higher-energy thermal photons preferentially sample smaller radii, where relativistic effects are stronger~\cite{ConnorsStark1977,Connors1980,Dovciak2008,Li2009,Schnittman2009}. Calculations in parametrized spacetimes have examined whether these effects can help distinguish a change in BH spin from a change in the metric~\cite{Krawczynski2012,Liu2015,Hoormann2016}.

A further contribution comes from returning radiation. Strong light bending
redirects some of the emitted photons onto the disc, where they can scatter
towards the observer \cite{Cunningham1976ApJ,Li2005Kerrbb}.
Even when the scattered radiation contributes only a modest fraction of the
observed flux, it can make a large contribution to the linear Stokes spectra.
\citet{Schnittman2009} showed that the relatively weak, disc-parallel
polarization of the direct thermal component can give way to a more strongly
polarized component oriented near the projected spin axis. When the two
contributions are comparable and nearly orthogonal, their linear Stokes
vectors partially cancel. This produces a minimum in the polarization degree
and a swing in the polarization angle. \citet{Taverna2020} examined how this
signature depends on the disc atmosphere and albedo. The \texttt{kynbbrr}
model has since been used to assess the spin sensitivity of such measurements
and to analyse soft-state observations
\cite{Mikusincova2023,Marra2024,Zhao2026GRS1739}.

The Imaging X-ray Polarimetry Explorer (IXPE) measures polarization in the
$2$--$8\,\mathrm{keV}$ band \cite{Soffitta2021,Weisskopf2022}. A growing number
of black hole X-ray binaries have been observed in the soft state
\cite{Dovciak2024}, which allows these predictions to be compared with data.
In Cyg~X-1, for example, the soft-state polarization has been interpreted in
terms of strong gravitational lensing and returning radiation~\cite{Steiner2024}. The large polarization measured in 4U~1630$-$47
illustrates the sensitivity of the signal to assumptions about the emitting
and scattering material \cite{Ratheesh2024}. Polarization has also been used
directly to bound the spin of LMC~X-3 and 4U~1957$+$115
\cite{Svoboda2024LMCX3,Marra2024}. For GRS~1739$-$278, \citet{Zhao2026GRS1739}
measured a band-integrated polarization degree of $(2.3\pm0.4)\%$ in the 2025
soft state and found evidence for an increase towards higher energies. Their
study combined IXPE and NuSTAR for broadband spectroscopy and interpreted the
IXPE Stokes spectra with the Kerr model \texttt{kynbbrr}, which favours a
rapidly spinning black hole ($a_*\simeq0.994$) viewed at $i\simeq54^\circ$,
with returning radiation dominating the polarization. The IXPE observations provide an opportunity to explore how the energy-dependent polarization constrains the same disc in a parametrized spacetime.

Existing models of the polarization of direct and returning disc radiation,
including \texttt{kynbbrr}, are formulated for the Kerr metric
\cite{Schnittman2009,Taverna2020,Mikusincova2023}.
In this work, we extend \texttt{ziji}\footnote{\url{https://github.com/ABHModels/ziji/}}
\cite{ziji1,ziji2} to compute the direct and returning thermal Stokes spectra
of a geometrically thin, optically thick disc in the Johannsen metric.
We benchmark the Kerr predictions against independent calculations, then
compare Kerr and Johannsen configurations.
We tabulate the spectra for application
to the IXPE observations of GRS~1739$-$278.

The manuscript is organized as follows. Section~\ref{sec2} describes the emission, reflection, and relativistic transport. Section~\ref{sec3} presents the Kerr benchmarks and Johannsen comparisons. Section~\ref{sec4} describes the source, the table model, and the observational application. Section~\ref{concl} summarizes our results. Unless otherwise stated, we use geometric units $G=c=1$ and we adopt the metric signature $(-,+,+,+)$.

\section{Model description}\label{sec2}

\subsection{Background metric, circular geodesics and thermal disc emission}\label{subsec:metric}

The ``canonical form'' of the line element of a stationary, axisymmetric, and asymptotically-flat spacetime is
\begin{align}
ds^2&=g_{tt}\,dt^2+2g_{t\phi}\,dt\,d\phi+g_{rr}\,dr^2+g_{\theta\theta}\,d\theta^2+g_{\phi\phi}\,d\phi^2
 \label{eq:genericmetric}
\end{align}
where the metric coefficients are independent of $t$ and $\phi$. We adopt the $\alpha_{13}$ specialization of the Johannsen metric~\cite{Johannsen2013}. In this case, the nonzero components are
\begin{align}
 g_{tt}&=-\frac{\Sigma(\Delta-a^2\sin^2\theta)}{B^2},\\
 g_{t\phi}&=-\frac{a\Sigma\sin^2\theta\left[(r^2+a^2)A_1-\Delta\right]}{B^2},\\
 g_{rr}&=\frac{\Sigma}{\Delta},\qquad g_{\theta\theta}=\Sigma,\\
 g_{\phi\phi}&=\frac{\Sigma\sin^2\theta}{B^2}
 \left[(r^2+a^2)^2A_1^2-a^2\Delta\sin^2\theta\right],
 \label{eq:johannsencomponents}
\end{align}
where
\begin{align}
 \Sigma&=r^2+a^2\cos^2\theta, & \Delta&=r^2-2Mr+a^2,\\
 A_1&=1+\alpha_{13}(M/r)^3, & B&=(r^2+a^2)A_1-a^2\sin^2\theta.
 \label{eq:johannsenfunctions}
\end{align}
Here $M$ is the mass, $a=J/M$, and $a_*=a/M$ is the dimensionless spin. For $\alpha_{13}=0$, we recover the Kerr metric.
To keep $B$ nonzero at and outside the outer horizon, we impose
\cite{Abdikamalov2019}
\begin{equation}
 \alpha_{13}>-\frac{1}{2}\left(1+\sqrt{1-a_*^2}\right)^4.
 \label{eq:alpha13-bound}
\end{equation}
Since $r_{\rm H}^2+a^2=2Mr_{\rm H}$ at the event horizon
$r_{\rm H}=M(1+\sqrt{1-a_*^2})$, the equatorial value of $B$ there is
$r_{\rm H}^2+2\alpha_{13}M^4/r_{\rm H}^2$, and
Eq.~\eqref{eq:alpha13-bound} is the condition that it be positive.

We use a Novikov--Thorne disc \cite{Novikov:1973,Page:1974}, geometrically thin and
optically thick, with a steady mass accretion rate $\dot M$ and zero torque
at the inner edge. We set the inner edge of the disc $r_{\rm in}$ at the innermost stable circular orbit (ISCO), $r_{\rm in}=r_{\rm ISCO}$. We require vertical stability there. The disc extends to an outer radius $r_{\rm out}$.

The orbital four-velocity of the material of the disc is
\begin{equation}
 u^\mu=u^t(1,0,0,\Omega),\qquad
 u^t=\big[-g_{tt}-2\Omega g_{t\phi}-\Omega^2g_{\phi\phi}\big]^{-1/2},
 \label{eq:fluidvelocity}
\end{equation}
where we evaluate the prograde angular velocity on the equator,
\begin{equation}
 \Omega=\frac{-\partial_r g_{t\phi}
 +\sqrt{(\partial_r g_{t\phi})^2-(\partial_r g_{tt})(\partial_r g_{\phi\phi})}}
 {\partial_r g_{\phi\phi}}.
 \label{eq:Omega}
\end{equation}
The specific orbital energy and angular momentum are $\mathcal E=-u_t$
and $\mathcal L=u_\phi$. The Novikov--Thorne flux from one face is
\begin{equation}
\begin{split}
 \mathcal F(r)&=-\frac{\dot M}{4\pi\sqrt{-\mathfrak g_{(3)}}}\,
 \frac{\partial_r\Omega}{(\mathcal E-\Omega\mathcal L)^2}\\
 &\quad\times\int_{r_{\rm in}}^{r}
 [\mathcal E(r')-\Omega(r')\mathcal L(r')]
 \frac{d\mathcal L}{dr'}\,dr',
\end{split}
 \label{eq:ntflux}
\end{equation}
where $\sqrt{-\mathfrak g_{(3)}}=\sqrt{g_{rr}(g_{t\phi}^{\,2}-g_{tt}g_{\phi\phi})}$
on the equator. The temperature follows from
$\mathcal F(r)=\sigma_{\rm SB}T_{\rm eff}^4(r)$, where $\sigma_{\rm SB}$ is the Stefan-Boltzmann constant. The radiative efficiency
is $\eta=1-\mathcal E(r_{\rm ISCO})$, so the nominal luminosity is
$L=\eta\dot Mc^2$, and we write $\dot m\equiv\dot M/\dot M_{\rm Edd}$, where $\dot M_{\rm Edd}=L_{\rm Edd}/(\eta \,c^2)$ and $L_{\rm Edd}$ is Eddington luminosity.

The atmosphere is represented by a diluted blackbody with color-correction factor $f_{\rm col}$ and color temperature $T_{\rm col}=f_{\rm col}T_{\rm eff}$ \citep{ShimuraTakahara1995,Davis2005}. Its emitted specific intensity per unit photon energy is
\begin{align}
 &I_{\rm e}(E_{\rm e},\mu_{\rm e})
 =\frac{1}{f_{\rm col}^{4}}B_{E_{\rm e}}\!\left(T_{\rm col}\right)
 \mathcal A(\mu_{\rm e}),\\
 &B_E(T)=\frac{2E^3}{h^3c^2}\frac{1}{\exp[E/(k_{\rm B}T)]-1},
 \label{eq:localspectrum}
\end{align}
where $\mu_{\rm e}=\cos\vartheta_{\rm e}$ and $\vartheta_{\rm e}$ is measured from the emitting face's normal. The angular law $\mathcal A(\mu)$ is
normalized by $2\int_0^1\mu\mathcal A(\mu)\,d\mu=1$, so the emergent
flux from one face reproduces $\mathcal F(r)$.

We use the angular intensity and linear polarization degree
$p_{\rm Ch}(\mu_{\rm e})$ of Chandrasekhar's semi-infinite electron-scattering
atmosphere \cite{Chandra1960}. In the fluid frame, the disc normal and photon
direction define the meridional plane. We denote by $I_\parallel$ and
$I_\perp$ the intensities polarized within and perpendicular to this plane,
respectively, and the Stokes parameter $Q$ can be written as $Q=I_\parallel-I_\perp$. Thermal emission is polarized
perpendicular to the meridional plane, so its electric vector is parallel to
the disc surface and perpendicular to the ray \cite{Schnittman2009}. The Stokes vector $\mathbf S\equiv(I,Q,U)^T$ of this thermal radiation at the emission point can be written as
\begin{equation}
 \mathbf S_{\rm e}^{\rm th}
 = I_{\rm e}\bigl(1,-p_{\rm Ch}(\mu_{\rm e}),0\bigr)^T.
 \label{eq:localstokes}
\end{equation}
The polarization degree $p_{\rm Ch}$ is zero at normal emission and
approaches $11.7\%$ at grazing emission. We set the circular polarization
to zero.

\subsection{Backward ray tracing and polarization transport}\label{subsec:transport}

We trace null rays backwards from an observer screen at distance $D$ and
inclination $i$, measured from the spin axis. The screen coordinates $(X,Y)$
are asymptotically Cartesian as described in Appendix A of Ref.~\cite{Liu2015}. We use the projected
spin axis as the positive-$Q$ direction on the screen, with position angle
increasing counterclockwise on the sky.

The null geodesic and parallel transport equations are integrated together:
\begin{align}
 \frac{dx^\mu}{d\lambda}&=k^\mu,\\
 \frac{dk^\mu}{d\lambda}&=-\Gamma^\mu_{\alpha\beta}k^\alpha k^\beta,\\
 \frac{df^\mu}{d\lambda}&=-\Gamma^\mu_{\alpha\beta}k^\alpha f^\beta,
 \label{eq:paralleltransport}
\end{align}
subject to
\begin{equation}
 k^\mu k_\mu=0,\qquad
 f^\mu k_\mu=0, \qquad f^\mu f_\mu=1.
 \label{eq:transportconstraints}
\end{equation}
Here $f^\mu$ is a transverse reference vector. The gauge transformation
$f^\mu\rightarrow f^\mu+Ck^\mu$ preserves its projected direction.
The invariants in Eq.~\eqref{eq:transportconstraints} provide integration
checks. Rays are followed to the first intersection with the disc within its
radial boundaries, to the capture boundary, or until they leave the tracing
domain.

At each disc intersection, we use the orthonormal tetrad comoving with
the circular flow \cite[Appendix~A.2]{ZhangDovciakBursa2019}. Its components and
dual coframe are
\begin{equation}
\begin{gathered}
 e^\mu{}_{(0)}=u^\mu,\qquad
 e^\mu{}_{(1)}=\frac{\delta^\mu_r}{\sqrt{g_{rr}}},\qquad
 e^\mu{}_{(2)}=\frac{\delta^\mu_\theta}{\sqrt{g_{\theta\theta}}},\\
 e^\mu{}_{(3)}=\frac{\delta^\mu_\phi+u_\phi u^\mu}{\sqrt{g_{\phi\phi}+u_\phi^2}},
 \qquad
 e^{(a)}{}_{\mu}=\eta^{(a)(b)}g_{\mu\nu}e^\nu{}_{(b)}.
\end{gathered}
 \label{eq:disk-coframe}
\end{equation}
Here $\delta^\mu_\nu$ is a Kronecker delta and
$\eta^{(a)(b)}=\operatorname{diag}(-1,1,1,1)$. For example, the local components
are $k^{(a)}=e^{(a)}{}_{\mu}k^\mu$ and $f^{(a)}=e^{(a)}{}_{\mu}f^\mu$.
The photon energy and emission angle in this frame are
\begin{equation}
 E_{\rm e}=-k_\mu u^\mu,\qquad
 \mu_{\rm e}=-\frac{|k_\mu n^\mu|}{k_\nu u^\nu},
 \label{eq:emissionangle}
\end{equation}
where
$n^\mu=\pm(0,0,1/\sqrt{g_{\theta\theta}},0)|_{\theta=\pi/2}$ is
the outward unit normal of the face under consideration. For a local
photon direction $\hat{\bm k}$, the unit projection of the face normal
onto the plane transverse to the ray defines $\hat{\bm e}_\parallel$.
The other transverse axis is $\hat{\bm e}_\perp=\hat{\bm k}\times\hat{\bm e}_\parallel$. We use $\psi$ for the signed change in
polarization angle between the source and destination Stokes bases,
as obtained by parallel transport. The Stokes rotation is
\begin{equation}
 \mathsf R(\psi)=\begin{pmatrix}
 1&0&0\\0&\cos2\psi&-\sin2\psi\\0&\sin2\psi&\cos2\psi
 \end{pmatrix},\qquad
 \mathbf S'=\mathsf R(\psi)\mathbf S.
 \label{eq:stokesrotation}
\end{equation}

\subsection{Energy shift and observed direct Stokes parameters}\label{subsec:direct}

The redshift factor between the local emitter and the distant observer is
\begin{equation}
 g_{\rm eo}\equiv\frac{E_{\rm obs}}{E_{\rm e}}
 =\frac{-k_\mu u_{\rm obs}^\mu}{-k_\nu u_{\rm e}^\nu}.
 \label{eq:geoshift}
\end{equation}
For an asymptotically static observer, $u^\mu_{\rm obs}\simeq(1,0,0,0)$. Liouville's theorem states that $I_E/E^3$ is invariant along a collisionless null ray, and the same frequency-cubed factor applies to $Q_E$ and $U_E$ in a parallel-transported polarization basis. Accordingly, the directly observed Stokes vector at energy $E_{\rm obs}$ is
\begin{equation}
 \mathbf S^{\rm dir}_{\rm obs}(E_{\rm obs})=
 \int_{\rm image}d\Omega_{\rm obs}\;
 g_{\rm eo}^{3}\,\mathsf R(\psi_{\rm eo})\,
 \mathbf S^{\rm th}_{\rm e}\!\left(\frac{E_{\rm obs}}{g_{\rm eo}}\right).
 \label{eq:directimage}
\end{equation}
Here $d\Omega_{\rm obs}=dX\,dY/D^2$ in the distant Euclidean-screen approximation.
For finite pixel areas $\Delta X_j\Delta Y_j$, Eq.~\eqref{eq:directimage} becomes
\begin{equation}
 \mathbf S^{\rm dir}_{\rm obs}(E)=\frac{1}{D^2}
 \sum_{j\in{\rm disc\ image}}\Delta X_j\Delta Y_j\,
 g_j^3\,\mathsf R(\psi_j)\,
 \mathbf S^{\rm th}_{{\rm e},j}(E/g_j).
 \label{eq:directpixels}
\end{equation}
The ray map from the screen to the emitting surface accounts for lensing and projection.

\subsection{Returning radiation: disc-to-disc propagation}\label{subsec:returning}

We compute the incident radiation by tracing a second set of rays backwards
from the receiving disc face in its comoving tetrad \cite{ziji1}. Each accepted
ray connects a receiving point $x_{\rm i}$ to an emitting point $x_{\rm e}$
on the disc. We retain the incoming direction and the corresponding emission
angle for the reflection calculation. 

For each accepted disc-to-disc trajectory, the energy shift is
\begin{equation}
 g_{\rm ei}=\frac{E_{\rm i}}{E_{\rm e}}=
 \frac{-k_\mu u_{\rm i}^\mu}{-k_\nu u_{\rm e}^\nu},
 \label{eq:discdiscshift}
\end{equation}
where both energies are measured in the respective comoving fluid frames. When the source emission is expressed as specific energy intensity, the incident Stokes vector associated with that ray, before local scattering, is
\begin{equation}
 \mathbf S^{\rm inc}_{\rm i}(E_{\rm i},\hat{\bm n}_{\rm i})=
 g_{\rm ei}^3\,\mathsf R(\psi_{\rm ei})\,
 \mathbf S_{\rm e}^{\rm th}(E_{\rm i}/g_{\rm ei},\hat{\bm n}_{\rm e}),
 \label{eq:incidentray}
\end{equation}
where $\hat{\bm n}_{\rm e}$ and $\hat{\bm n}_{\rm i}$ are the photon
directions in the emitting and receiving frames. The receiving face has
outward normal $\hat{\bm n}_{\rm disc}$ and incidence cosine
$\mu_{\rm i}=|\hat{\bm n}_{\rm i}\cdot\hat{\bm n}_{\rm disc}|$.
The angle $\psi_{\rm ei}$ rotates the emitted Stokes vector into the
local basis for the incident ray at the reflecting surface.

\subsection{Local reflection and the returned component}\label{subsec:scattering}

We adopt Chandrasekhar's diffuse-reflection law for a
semi-infinite, plane-parallel electron-scattering
atmosphere \cite{Chandra1960}, assuming elastic
scattering in the rest frame of the disc fluid.
For an outgoing direction $\hat{\bm n}_{\rm o}$,
the reflected Stokes vector is
\begin{equation}
 \mathbf S^{\rm ret}_{\rm loc}
 (E_{\rm i},\hat{\bm n}_{\rm o},x_{\rm i})
 = A_{\rm r}\int_{\Omega_{\rm inc}}
 \mu_{\rm i}\,\mathbf K_{\rm oi}\,d\Omega_{\rm i},
 \label{eq:scatteroperator}
\end{equation}
where $A_{\rm r}\in[0,1]$ is the energy-independent albedo, which determines the fraction of incident radiation that is reflected, and $\mathbf K_{\rm oi}$ is the Stokes response
to radiation incident from a given direction.
In the local polarization bases of the incident
and outgoing rays,
\begin{equation}
 \begin{pmatrix}
 K_\parallel\\K_\perp\\K_U
 \end{pmatrix}
 =\frac{3\,\mathsf D\,\mathsf S_{\rm Ch}}
 {16\pi(\mu_{\rm o}+\mu_{\rm i})}
 \begin{pmatrix}
 (I_{\rm i}+Q_{\rm i})/2\\
 (I_{\rm i}-Q_{\rm i})/2\\
 U_{\rm i}
 \end{pmatrix},
 \label{eq:chandra-stokes-matrix}
\end{equation}
where $(I_{\rm i},Q_{\rm i},U_{\rm i})$ are given
by Eq.~\eqref{eq:incidentray},
$\mathsf D=\operatorname{diag}(1,1,2)$, and
$\mathsf S_{\rm Ch}=[S_{jk}]$ is the Chandrasekhar
angular matrix \cite[Appendix~A]{Taverna2020}.
Its elements depend on the incidence and emergence
cosines, $\mu_{\rm i}$ and $\mu_{\rm o}$, and the
relative azimuth of the two rays, with all angles
measured in the comoving tetrad frame.

The resulting Stokes response is
$\mathbf K_{\rm oi}=
(K_\parallel+K_\perp,K_\parallel-K_\perp,K_U)^T$.
The factor $1/\pi$ arises from the conversion
between Chandrasekhar's incident-beam flux
convention and specific intensity.
For conservative reflection,
\begin{equation}
 \int_{\Omega_{\rm out}}
 \mu_{\rm o}(K_\parallel+K_\perp)\,d\Omega_{\rm o}
 = I_{\rm i},
\end{equation}
ensuring local flux conservation at unit albedo.

We sum the angularly resolved contributions using cell weights
$\Delta\lambda_{\rm ang}\,\Delta\phi_{\rm i}$, with
$\lambda_{\rm ang}=\tfrac12\sin^2\vartheta_{\rm i}$ and
$\mu_{\rm i}=\cos\vartheta_{\rm i}$ for the incidence angle measured from
the face normal toward the incoming ray's origin. This weight already
includes the incidence projection. We consider up to second return for Kerr benchmark and demonstrative calculations for Johannsen spacetime. However, we retain the first return as the second iteration did not contribute significantly within IXPE band (see also Sec. \ref{subsec:table-model}). The diffuse reflection includes local multiple
scattering within the atmosphere. 
Disc heating due to self-irradiation is neglected in this work. 

The local physics is deliberately simple. The atmosphere is a semi-infinite,
pure electron-scattering medium, the reflection has a single energy-independent albedo
$A_{\rm r}$, and $f_{\rm col}$ is the same at all radii. The polarization of
the returned component therefore does not depend on the ionization state or
vertical structure of the disc. The thermal
structure follows the Novikov--Thorne prescription evaluated with the circular
orbits of the chosen spacetime. Finally, the model contains only
thermal photons and their returning radiation.

\subsection{Observed Stokes spectra and polarization observables}\label{subsec:observables}
We apply the observer-screen transfer to the outgoing returned component,
then sum the signed spectra:
\begin{align}
 \mathbf S_{\rm obs}^{\rm ret}(E)&=
 \int_{\rm image}d\Omega_{\rm obs}\;g_{\rm io}^3
 \mathsf R(\psi_{\rm io})\,
 \mathbf S_{\rm loc}^{\rm ret}(E/g_{\rm io}),\\
 \mathbf S_{\rm obs}^{\rm tot}(E)&=
 \mathbf S_{\rm obs}^{\rm dir}(E)+\mathbf S_{\rm obs}^{\rm ret}(E).
 \label{eq:stokestotal}
\end{align}
Here $g_{\rm io}$ is the energy shift from the reflection site to the
observer. The linear Stokes vectors of the two components share the same
observer basis.

The observed linear polarization degree and position angle are then obtained from
\begin{align}
 &\mathrm{PD}(E)=\frac{\sqrt{Q_{\rm obs}^2(E)+U_{\rm obs}^2(E)}}{I_{\rm obs}(E)},\\
 &\mathrm{PA}(E)=\frac12\operatorname{atan2}\!\left(U_{\rm obs}(E),Q_{\rm obs}(E)\right).
 \label{eq:pdpa}
\end{align}
The PA is measured relative to the projected spin axis, is defined modulo
$180^\circ$, and is undefined at zero PD.

\section{Results}\label{sec3}

\subsection{Kerr benchmarks}\label{subsec:benchmarks}

\begin{figure*}
    \centering
    \includegraphics[width=0.9\linewidth]{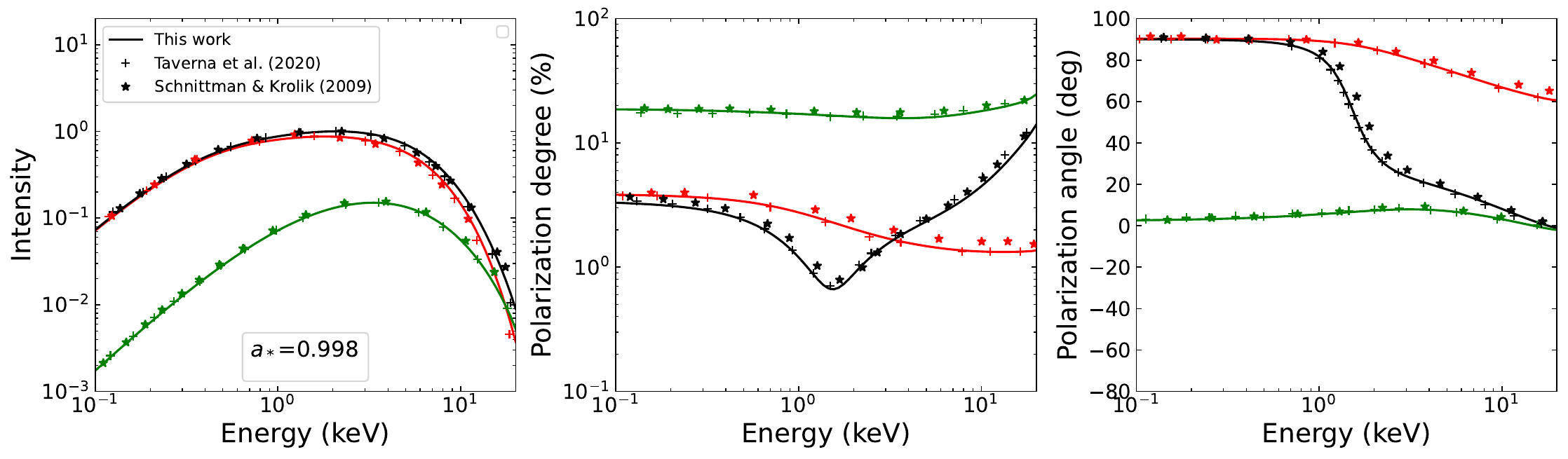}
    \includegraphics[width=0.9\linewidth]{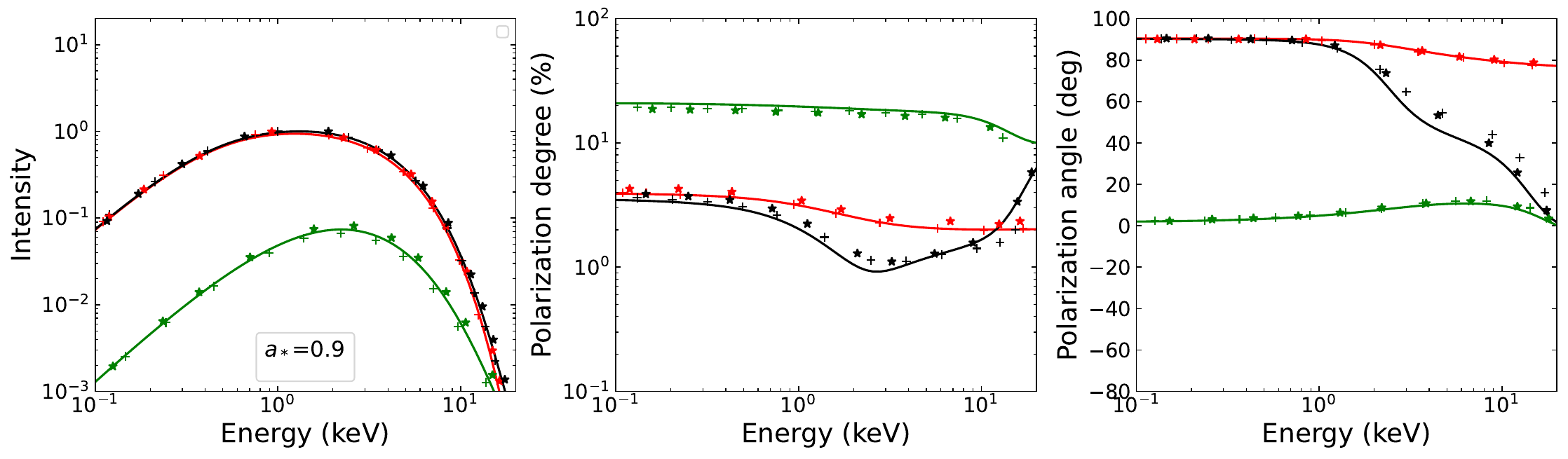}
    \includegraphics[width=0.9\linewidth]{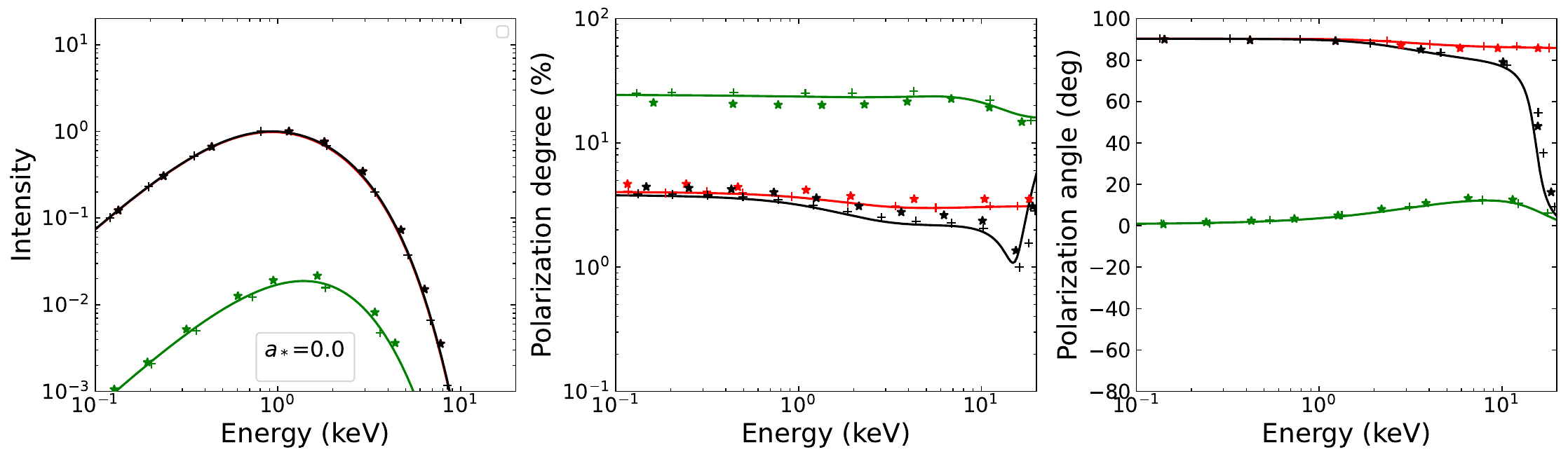}
    \caption{Kerr benchmark at $i=75^\circ$. From top to bottom,
    $a_*=0.998$, $0.9$, and $0$. The columns show intensity,
    polarization degree, and polarization angle. Red, green, and black
    denote direct, returning, and total radiation, respectively.
    Curves show \texttt{ziji} and markers show the published comparisons
    \cite{Taverna2020,Schnittman2009}. Each calculation's intensity curves
    share the peak of its own total spectrum as the normalization.
    PAs are shown in a common convention with zero along the projected
    spin axis. The data points from Schnittman \& Krolik (2009) and Taverna et al. (2020) were digitized from the published figures using \href{https://automeris.io/}{WebPlotDigitizer}.}
    \label{fig:1}
\end{figure*}

We compare our backward ray tracing with the calculations of
\citet{Taverna2020} and with the independent, emitter-to-observer
calculations of \citet{Schnittman2009}. To ensure that we use the same parameters as in the published calculations, we adopt $M=10\,M_\odot$,
$f_{\rm col}=1.8$, $L=0.1 L_{\rm Edd}$ and a conservative reflection for our Kerr benchmark. 
Figure~\ref{fig:1} compares peak-normalized spectra and polarization features.

The benchmark setup uses 500 points on a logarithmic radial grid
from the ISCO to $100\,GM/c^2$. At each receiving radius, we first perform an angular scan
on a $100\times100$ grid to identify the region of the local
sky from which photons returning from the disc arrive.
This region is subsequently sampled using a finer
$200\times200$ grid in projected solid angle to evaluate
the contribution of returning radiation. Disc axisymmetry
allows us to compute the incident radiation once per radius.

Figure~\ref{fig:1} shows the Kerr benchmark at $i=75^\circ$.
The $60^\circ$ and $45^\circ$ comparisons are shown in
Appendix~\ref{app:kerr}. 

The calculations show overall good agreement with the
previously published results. For instance, for
$i=75^\circ$ and $a_*=0.9$, the maximum discrepancy in
the polarization angle with respect to the results of
\citet{Schnittman2009} is less than $6^\circ$, occurring
at approximately $4.4\,\mathrm{keV}$. The differences
in the polarization degree do not exceed $0.2$ percentage
points, while those in the peak-normalized intensity difference is below $0.15\%$. The comparison
with \citet{Taverna2020} yields discrepancies of a similar
magnitude, except for the high-energy polarization
signatures at $a_*=0.9$ and $i=45^\circ$ and $60^\circ$,
as discussed below. We note that the reference
data points were digitized from the published figures
and may therefore be subject to small digitization
uncertainties.

For lower BH spins, direct radiation dominates most of
the intensity spectrum, whereas the contribution of
returning radiation becomes more pronounced for
$a_*=0.998$, particularly above approximately
$2\,\mathrm{keV}$. Regarding polarization, direct
radiation dominates the observed signal at low energies.
Since the polarization directions of the direct and
returning components are approximately orthogonal,
their linear Stokes parameters partially cancel,
producing a minimum in the total polarization degree.
Beyond this minimum, returning radiation dominates
the polarization signal, accompanied by a characteristic
rotation of the polarization angle. For the configurations
considered here, this transition shifts towards lower
energies with increasing BH spin.

An interesting feature emerges when comparing our
results with those presented in Fig.~5 of
\citet{Taverna2020}. For $a_*=0.9$ and inclination
angles of $i=45^\circ$ and $60^\circ$, these authors
reported a secondary minimum in the polarization degree,
accompanied by a rapid rotation of the polarization
angle of returning radiation at approximately
$20\,\mathrm{keV}$. They associated this behaviour
with a critical point in the spatial polarization
pattern and verified that the feature persisted upon
increasing the resolution of the energy, radial,
and angular grids.

\begin{figure*}
    \centering
    \includegraphics[width=0.9\linewidth]{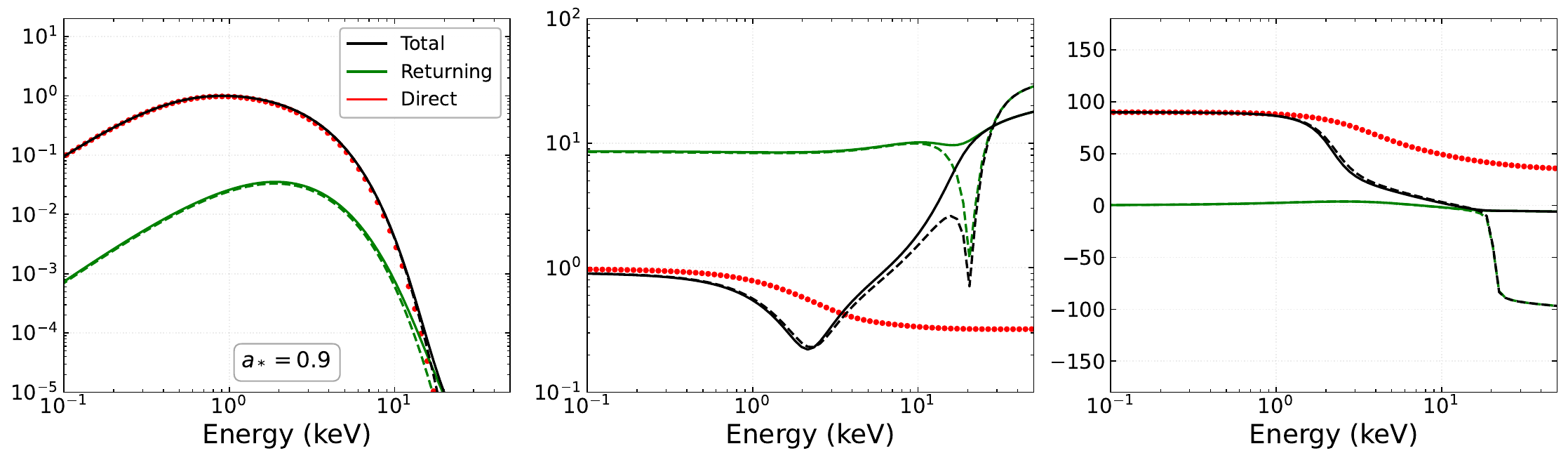}
    \includegraphics[width=0.9\linewidth]{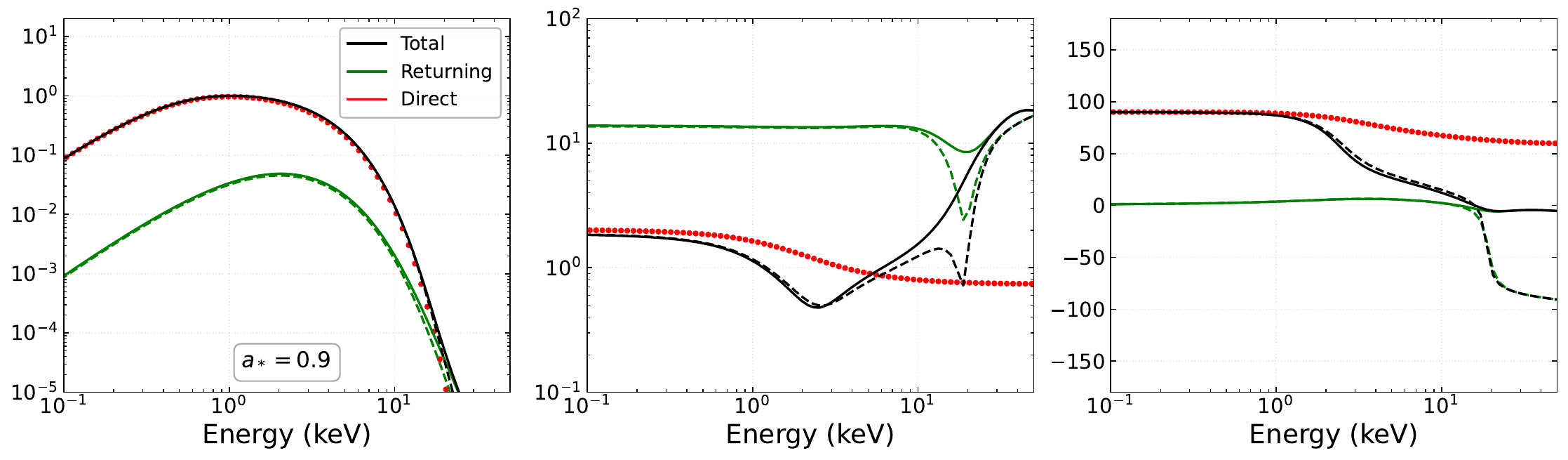}
    \caption{Observed intensity spectrum (left column),
    polarization degree (middle column), and polarization
    angle (right column) for $a_*=0.9$ at inclination
    angles of $i=45^\circ$ (upper row) and $i=60^\circ$
    (lower row), illustrating the effects of successive
    returning orders. Black, green, and red curves denote the total, returning, and direct radiation components, respectively. Solid lines include scattering up to second order, whereas dashed lines include only first-order scattering. The remaining model parameters are
    the same as in Fig.~\ref{fig:1}.}
    \label{fig:higher-order-returning}
\end{figure*}

As shown in Fig.~\ref{fig:higher-order-returning},
our calculations reproduce this behaviour when only
the first disc re-encounter is considered. However,
the secondary polarization minimum and the associated
rotation of the polarization angle disappear when
second-order returning radiation is included.
The inclusion of the third returning order produces
negligible additional changes up to $50\,\mathrm{keV}$,
indicating convergence with respect to the returning
order over this energy range for the configurations
considered.

This behaviour can be understood by examining the
individual contributions of successive returning orders
to the observed Stokes parameters. The spectra of
higher-order returning radiation are progressively
harder, such that the second-order component becomes
dominant around the energy of the secondary polarization
minimum. While the Stokes parameter $Q$ of the first-order
returning component changes sign at approximately
$20\,\mathrm{keV}$, the contributions from the second
and third returning orders remain positive.
Their inclusion therefore prevents the sign reversal
of the combined Stokes parameter $Q$, suppressing
the secondary polarization minimum and the associated
rotation of the polarization angle.

These results demonstrate that restricting returning
radiation to the first disc re-encounter may be
insufficient for accurately predicting the high-energy
polarization signatures. Although convergence with
respect to the returning order is not guaranteed
above $50\,\mathrm{keV}$, the adopted elastic-scattering
approximation also becomes increasingly inadequate
at high energies owing to Compton recoil, particularly
for photons undergoing multiple disc re-encounters.

\subsection{Spectropolarimetric signatures in the Johannsen spacetime}
\label{subsec:johannsen}
\textcolor{red}{\begin{table}[t]
    \caption{Largest differences in total PD and PA
    between each Johannsen model and Kerr at the listed spin and
    inclination, over $2$--$8\,\mathrm{keV}$. The two maxima can occur
    at different energies.}
    \label{tab:johannsen-polarization}
    \begin{ruledtabular}
    \begin{tabular}{ccrrr}
        $a_*$ & $i$ & $\alpha_{13}$ & Max.\ PD difference & Max.\ PA difference \\
              & (deg) & & (percentage points) & (deg) \\
        \hline
        0    & 45 & $-1$   & 0.03 & 7.7 \\
        0    & 45 & $+1$   & 0.03 & 5.5 \\
        0    & 75 & $-1$   & 0.14 & 1.5 \\
        0    & 75 & $+1$   & 0.11 & 1.1 \\[2pt]
        0.5  & 45 & $-1$   & 0.16 & 13.0 \\
        0.5  & 45 & $+1$   & 0.07 & 10.1 \\
        0.5  & 75 & $-1$   & 0.29 & 6.4 \\
        0.5  & 75 & $+1$   & 0.21 & 3.6 \\[2pt]
        0.99 & 45 & $-0.5$ & 0.75 & 10.9 \\
        0.99 & 45 & $+1$   & 2.51 & 49.9 \\
        0.99 & 75 & $-0.5$ & 0.46 & 19.2 \\
        0.99 & 75 & $+1$   & 1.24 & 42.7 \\
    \end{tabular}
    \end{ruledtabular}
\end{table}}
For all configurations, we fix the nominal luminosity at $L=0.1L_{\rm Edd}$, adopting a BH mass of $M=10\,M_\odot$, a color correction factor of
$f_{\rm col}=1.8$, and an albedo of $A_{\rm r}=1$. The mass accretion rate is adjusted for each configuration
according to its radiative efficiency,
$\eta=1-\mathcal{E}(r_{\rm ISCO})$, such that
$L=\eta\,\dot{M}c^2$. 

\begin{figure*}
    \centering
    \includegraphics[width=0.9\linewidth]{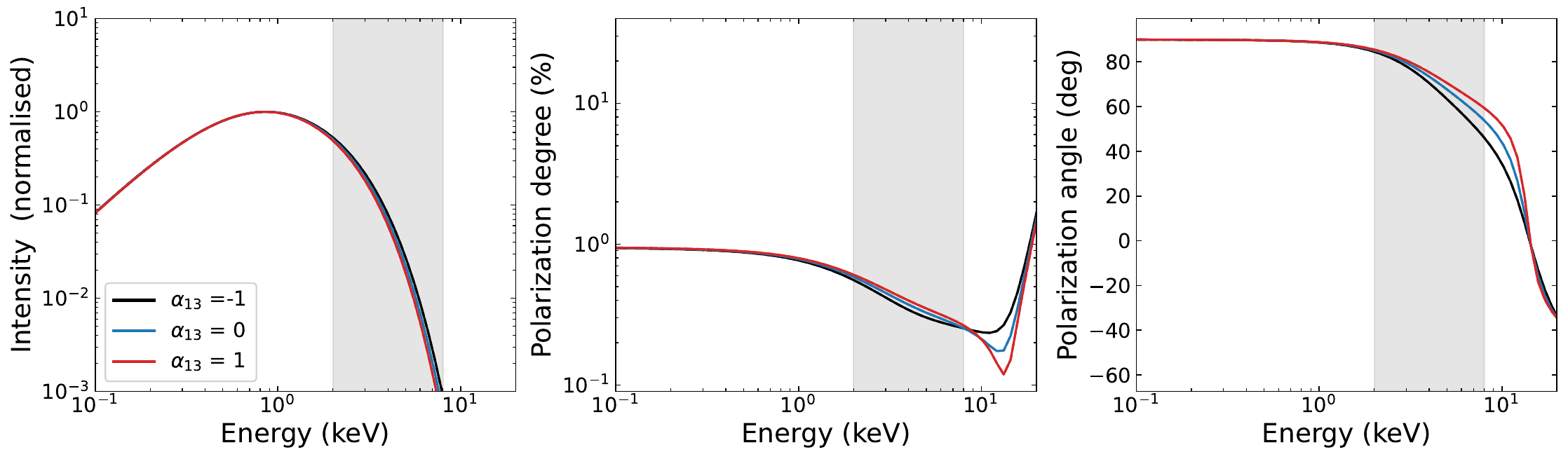}
    \includegraphics[width=0.9\linewidth]{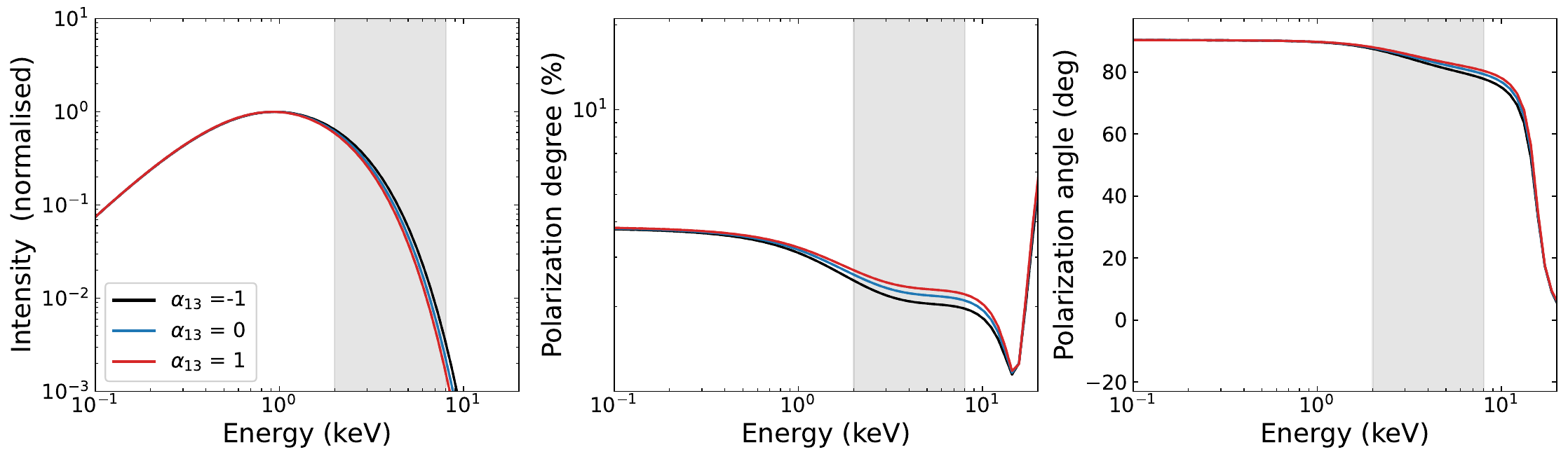}
    \caption{Total intensity spectra, polarization degree,
    and polarization angle for a BH spin of $a_*=0$
    and different values of the deformation parameter
    $\alpha_{13}$. The upper and lower rows correspond
    to inclination angles of $i=45^\circ$ and
    $i=75^\circ$, respectively. The intensity spectrum
    of each configuration is normalized to its own
    peak value. The shaded region indicates the
    $2$--$8\,\mathrm{keV}$ energy band of IXPE.}
    \label{fig:model-comparison-A}
\end{figure*}

\begin{figure*}
    \centering
    \includegraphics[width=0.9\linewidth]{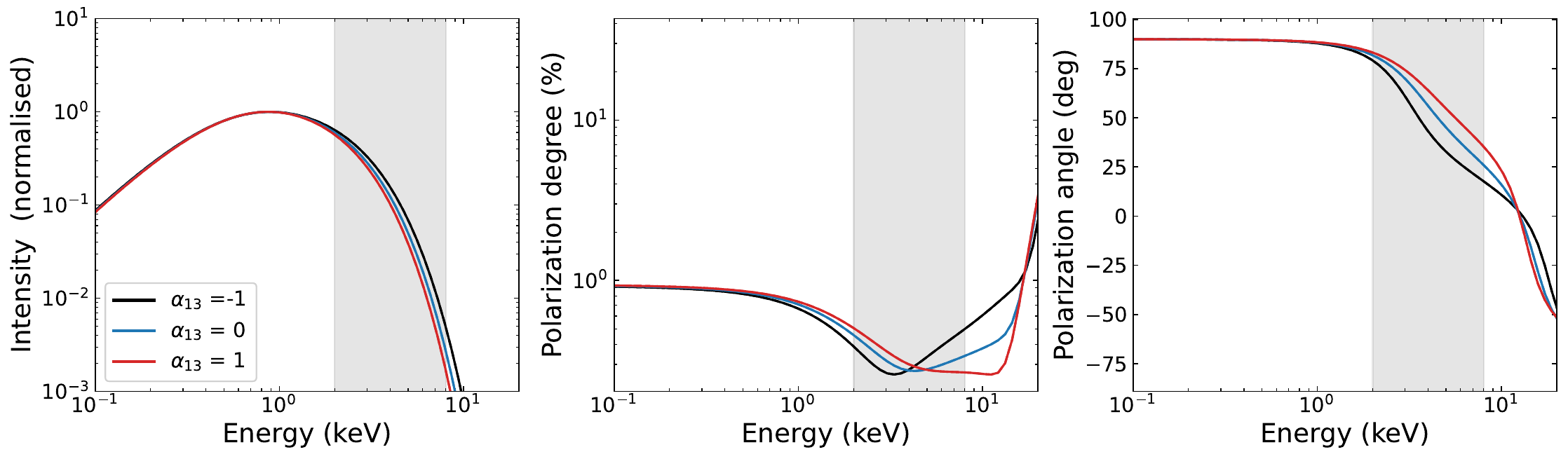}
    \includegraphics[width=0.9\linewidth]{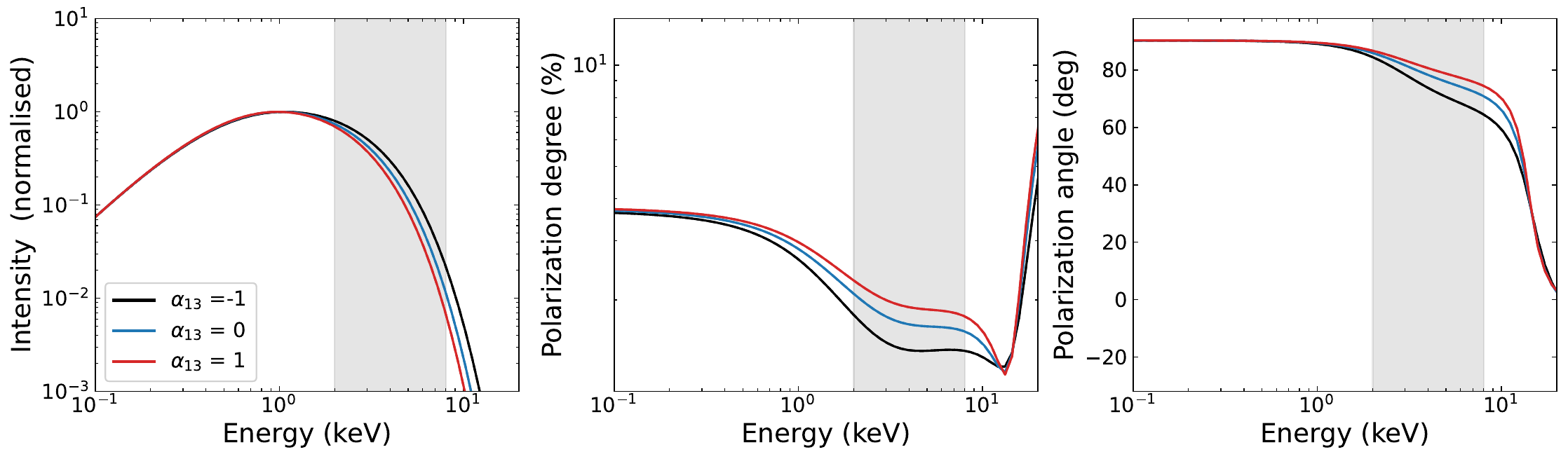}
    \caption{Same as Fig.~\ref{fig:model-comparison-A},
    but for $a_*=0.5$.}
    \label{fig:model-comparison-B}
\end{figure*}

\begin{figure*}
    \centering
    \includegraphics[width=0.9\linewidth]{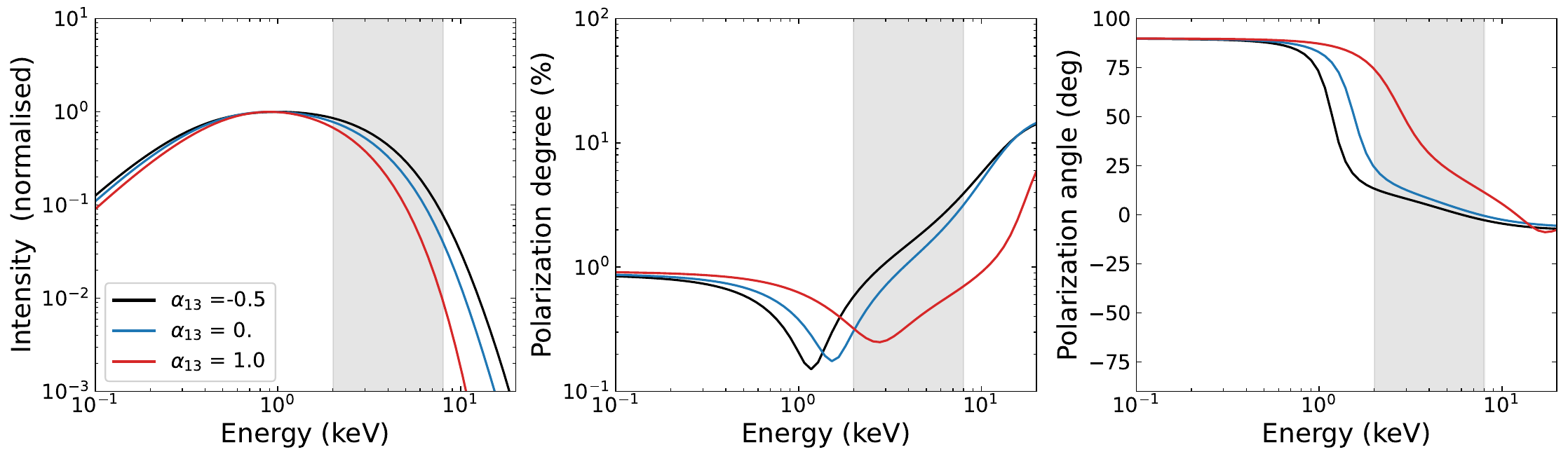}
    \includegraphics[width=0.9\linewidth]{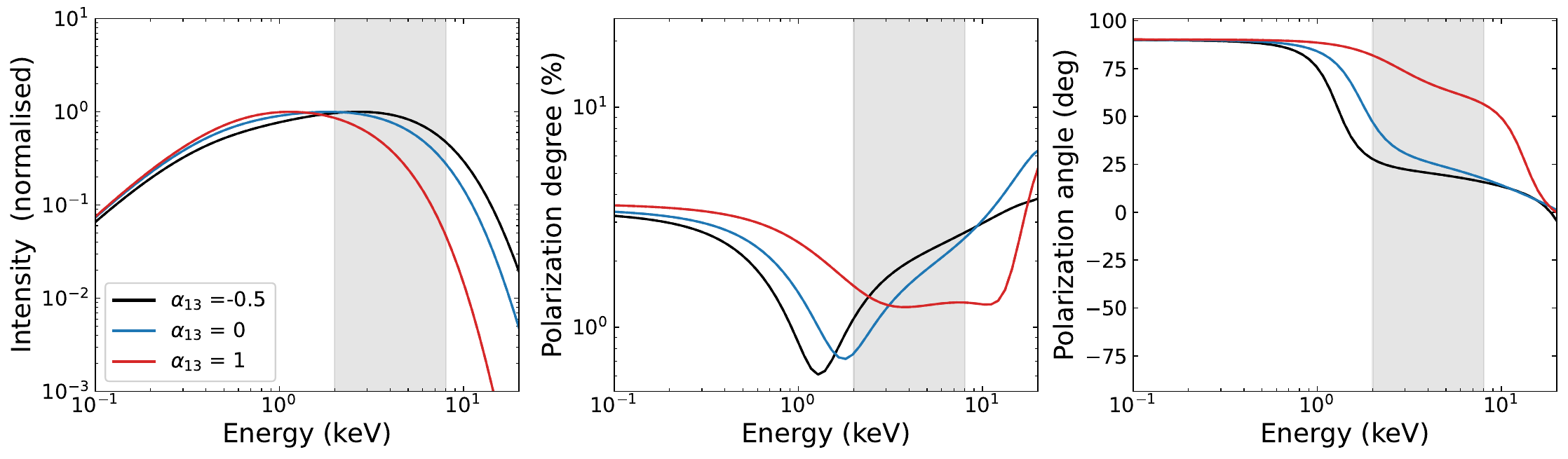}
    \caption{Same as Fig.~\ref{fig:model-comparison-A},
    but for $a_*=0.99$.}
    \label{fig:model-comparison-C}
\end{figure*}

Figures~\ref{fig:model-comparison-A}--\ref{fig:model-comparison-C}
show the predicted spectra and polarization signatures for
three values of the BH spin parameter,
$a_*=0,\,0.5,\,0.99$, respectively.
In each figure, the upper and lower rows correspond to
inclination angles of $i=45^\circ$ and $i=75^\circ$,
respectively. We consider three values of the deformation
parameter, $\alpha_{13}=-1,\,0,\,1$, for $a_*=0$ and
$a_*=0.5$, and $\alpha_{13}=-0.5,\,0,\,1$ for
$a_*=0.99$, taking into account the regularity condition
given in Eq.~\eqref{eq:alpha13-bound}.

In Table~\ref{tab:johannsen-polarization}, each row compares one
Johannsen calculation with its Kerr counterpart ($\alpha_{13}=0$) at
the same spin and inclination. We subtract the two predictions at each
energy and report the largest absolute offset in total PD and in total
PA separately over $2$--$8\,\mathrm{keV}$. For example, at $a_*=0.5$
and $i=75^\circ$, setting $\alpha_{13}=-1$ changes the PD by at most
$0.29$ percentage points and the PA by at most $6.4^\circ$. At the
same spin and deformation, the PA offset reaches $13.0^\circ$ at
$i=45^\circ$, where both calculations have a PD of about $0.3\%$ at
that energy. The normalized intensity spectra remain similar at this
spin.
At $a_*=0.99$, $\alpha_{13}=1$ gives the largest offsets at both
inclinations. At $i=45^\circ$ the PD offset reaches $2.51$ percentage
points at $8\,\mathrm{keV}$, and the PA offset reaches $49.9^\circ$
near $2.1\,\mathrm{keV}$. At $i=75^\circ$, the corresponding maxima
are $1.24$ percentage points and $42.7^\circ$. The normalized
intensity also shows larger differences at this spin.

These results suggest that the sensitivity of the
spectropolarimetric observables to the deformation
parameter increases with BH spin for the configurations
considered. In particular, polarization measurements may
provide complementary information in cases where the
differences in the thermal intensity spectra alone
are relatively small.

\section{Application to GRS~1739$-$278}\label{sec4}

In an observational fit, inclination and the parameters controlling the
thermal spectrum can vary together with spin and deformation. We therefore
tabulate the same Stokes calculation across a grid of configurations.
The soft-state IXPE observations of GRS~1739$-$278 \cite{Zhao2026GRS1739}
provide intensity and polarization spectra with which to assess whether the
differences illustrated in Section~\ref{subsec:johannsen} help separate spin
and deformation.

\subsection{The source and the observations}\label{subsec:source}

GRS~1739$-$278 is a transient black hole candidate in the Galactic bulge,
discovered by SIGMA/Granat during an outburst in 1996
\cite{Paul1996,Vargas1997}. A distance of $6$--$8.5\,\mathrm{kpc}$ was
estimated from the dust-scattering halo \cite{Greiner1996}. Reflection modelling
of the 2014 outburst gave a moderately high spin, $a_*=0.8\pm0.2$, and an inclination of
about $43^\circ$ \cite{Miller2015}, while a later analysis found
$a_*=0.97^{+0.02}_{-0.07}$ but a higher inclination of about $70^\circ$
\cite{Draghis2024}. The mass is poorly known: an upper limit of
$18.3\,M_\odot$ was derived from the high state of the 2014 outburst, and
$2.0$--$9.5\,M_\odot$ if the empirical transition luminosity is assumed
\cite{Wang2018}, whereas the Kerr polarimetric fit of \citet{Zhao2026GRS1739}
gives about $16\,M_\odot$ at a fixed distance of $7\,\mathrm{kpc}$. 
After the 2014 outburst the source showed at least two mini-outbursts \cite{YanYu2017}, and
a new outburst began in September 2025 \cite{Zhao2026GRS1739}.

IXPE \cite{Weisskopf2022,Soffitta2021} observed GRS~1739$-$278 from 2025
September 29 to October 1 for 98.6~ks (ObsID 04251001), near the flux peak of the
outburst and close to its softest state. DU2 was unavailable, so only DU1 and
DU3 provided data. 

\citet{Zhao2026GRS1739} measured $\mathrm{PD}=(2.3\pm0.4)\%$ and
$\mathrm{PA}=62^\circ\pm5^\circ$ over $2$--$8\,\mathrm{keV}$. The PD rises from
about $2\%$ at $2\,\mathrm{keV}$ to about $10\%$ in the $6$--$8\,\mathrm{keV}$
bin, while the PA is constant within the uncertainties. Their broadband fit
finds negligible hard Comptonization, so the source is in a thermal-dominated
soft state \cite{Remillard2006}, but requires a reflection component in addition
to the thermal disc. Fitting the IXPE Stokes spectra with \texttt{kynbbrr} at
$f_{\rm col}=1.7$ and $D=7\,\mathrm{kpc}$, they obtain
$a_*=0.994^{+0.004}_{-0.003}$, $i=54^{+8}_{-4}$~degrees, an albedo
$A=1^{+0}_{-0.3}$, and an orientation of the projected axis on the sky
$\chi_{\rm ax}=58^\circ\pm4^\circ$. The orientation does not affect the spectral shape
and is constrained by the polarization alone. In that fit the returning radiation
dominates the polarization and the observed PA lies close to the projected axis.

\subsection{Table model}\label{subsec:table-model}

The table provides signed $I,Q,U$ photon fluxes integrated over observed
energy bins. Second-order returning radiation changes the total spectra only weakly within the IXPE band. The largest change occurs at $a_*=0.9$ for $i=45^0$ and $i=60^0$, where including the second return alters the total PD by at most 0.16 percentage points (at 8 keV, the upper edge of the band) and the total PA by less than $4^0$ (at 2.74 and 3.45 keV). The total intensity is unchanged. We therefore retain first-order returns in the table model. The larger second-order effects at higher energies, which are shown separately in Fig. 2, lie outside the IXPE band.  It stores separate spectra for the direct and unit-albedo
first-return components, which are combined as
$\mathbf S_{\rm obs}^{\rm dir}+A_{\rm r}\mathbf S_{\rm obs}^{\rm ret}(A_{\rm r}=1)$.
The grid uses 21 spin values and 18 values of $\cos i$. At each spin, we sample 30 values of \(\alpha_{13}\) in the range
\[
-\frac{1}{3}\left(1+\sqrt{1-a_*^2}\right)^4
\leq \alpha_{13}\leq 5,
\]
including both endpoints and the Kerr value \(\alpha_{13}=0\). The lower bound is a conservative choice for the table grid and lies within the regularity limit of Eq. (8). The model
interpolates the signed Stokes spectra between sampled configurations.

The table uses $\dot m=\eta\dot M c^2/L_{\rm Edd}=L/L_{\rm Edd}$.
The reference spectra use $M=10\,M_\odot$ and $\dot m=0.1$,
with $f_{\rm col}=1.7$, $r_{\rm out}=500\,GM/c^2$, and a reference distance
of $7\,\mathrm{kpc}$. The table stores the spectra in 800 logarithmic energy
bins from $0.001$ to $100\,\mathrm{keV}$. Thermal scaling allows the
mass and accretion-rate parameter to vary, and $A_{\rm r}$ controls the
reflected contribution. For fitting we adopt $0.45\leq a_*\leq0.998$
and the tabulated inclination range of approximately $3^\circ$--$87^\circ$.
This domain contains the Kerr fit of \citet{Zhao2026GRS1739}. The color-correction factor
$f_{\rm col}=1.7$ is the value adopted in that analysis. To express the interpolated Stokes spectra in sky
coordinates, we rotate them by $\mathsf R(\chi_{\rm ax})$, where
$\chi_{\rm ax}$ is the position angle of the projected spin axis measured
from celestial north through east. 
The table's spin-dependent deformation domain lies within the regularity
bound in Eq.~\eqref{eq:alpha13-bound}.

\subsection{IXPE fits}\label{subsec:ixpe-fits}

We use the grouped spectra of \citet{Zhao2026GRS1739} and jointly fit Stokes
$I$, $Q$, and $U$ from DU1 and DU3 over $2$--$8\,\mathrm{keV}$, with
30 bins per spectrum. In XSPEC we use the model
\texttt{plabs} $\times$ \texttt{constant} $\times$ \texttt{TBabs}
$\times$ \texttt{polrot} $\times$ \texttt{ZIJI\_POL\_U}.
\texttt{TBabs} describes interstellar absorption, and \texttt{polrot}
rotates the linear Stokes spectra by the sky position angle $\chi_{\rm ax}$ of the
projected disc axis. We allow a relative normalization and a power-law
tilt for DU3, with DU1 as the reference. The model normalization is fixed
to unity for the reference distance of $7\,\mathrm{kpc}$.
We first fix $\alpha_{13}$ to zero for the Kerr fit, then free it for the
Johannsen fit.
Table~\ref{tab:ixpe-fits} reports the fitted values and Fig.~\ref{fig:ixpe-contours} shows the joint constraints in the plane
$(a_*,\alpha_{13})$.

\begin{table*}[tbp]
    \centering
    \caption{Fits to the IXPE Stokes spectra of GRS~1739$-$278 from
    \citet{Zhao2026GRS1739}. The distance and color-correction factor are
    fixed at $7\,\mathrm{kpc}$ and $1.7$, respectively.}
    \label{tab:ixpe-fits}
    \renewcommand{\arraystretch}{1.10}
    \begin{ruledtabular}
    \begin{tabular}{llcc}
        Model component & Parameter & Kerr & Johannsen \\
        \hline
        \texttt{TBabs} & $N_{\rm H}$ ($10^{22}\,\mathrm{cm}^{-2}$)
            & $3.55^{+0.06}_{-0.07}$ & $3.56^{+0.05}_{-0.11}$ \\
        \texttt{polrot} & $\chi_{\rm ax}$ (deg)
            & $54^{+4}_{-4}$ & $55^{+6}_{-4}$ \\
        \texttt{ZIJI\_POL\_U} & Albedo $A$
            & $1.0^{\mathrm{b}}_{-0.3}$ & $1.0^{\mathrm{b}}_{-0.5}$ \\
            & Spin $a_*$ & $0.9928^{\mathrm{b}}_{-0.0018}$ & $0.986^{\mathrm{b}}_{-0.008}$ \\
            & $\alpha_{13}$ & $0$ (fixed) & $-0.20^{+0.27}_{-0.42}$ \\
            & $M$ ($M_\odot$) & $16.3^{+4}_{-2.1}$ & $15.9^{+7}_{-1.6}$ \\
            & $\dot M/\dot M_{\rm Edd}$ & $0.041^{+0.006}_{-0.007}$ & $0.043^{+0.007}_{-0.01}$ \\
            & $i$ (deg) & $55^{+5}_{-3}$ & $51^{+10}_{-8}$ \\
            & Stokes selector & $-1$ (fixed) & $-1$ (fixed) \\
            & Normalization & $1$ (fixed) & $1$ (fixed) \\
        \texttt{plabs} & Index (DU1) & $0$ (fixed) & $0$ (fixed) \\
            & Index (DU3) & $0.0000^{+0.0010}_{\mathrm{b}}$ & $0.0000^{+0.0010}_{\mathrm{b}}$ \\
            & Coefficient (both) & $1$ (fixed) & $1$ (fixed) \\
        \texttt{constant} & IXPE (DU1) & $1$ (fixed) & $1$ (fixed) \\
            & IXPE (DU3) & $0.9960^{+0.0015}_{-0.0012}$ & $0.9960^{+0.0015}_{-0.0013}$ \\
        \hline
            & $\chi^2/\mathrm{dof}$ & $208.05/171$ & $207.87/170$ \\
    \end{tabular}
    \end{ruledtabular}
    \par\smallskip
    \begin{minipage}{\linewidth}
    \footnotesize\raggedright
    The uncertainties are given at $1\sigma$ confidence level for one parameter of interest ($\Delta\chi^2=1$).
    The superscript or subscript $\mathrm{b}$ denotes a model boundary
    reached before a statistical crossing. The upper bounds are $0.9982$
    for $a_*$ and $1$ for $A$. The lower bound is $0$ for the DU3 index.
    \end{minipage}
\end{table*}

\begin{figure*}[tbp]
    \centering
    \includegraphics[width=0.97\linewidth]{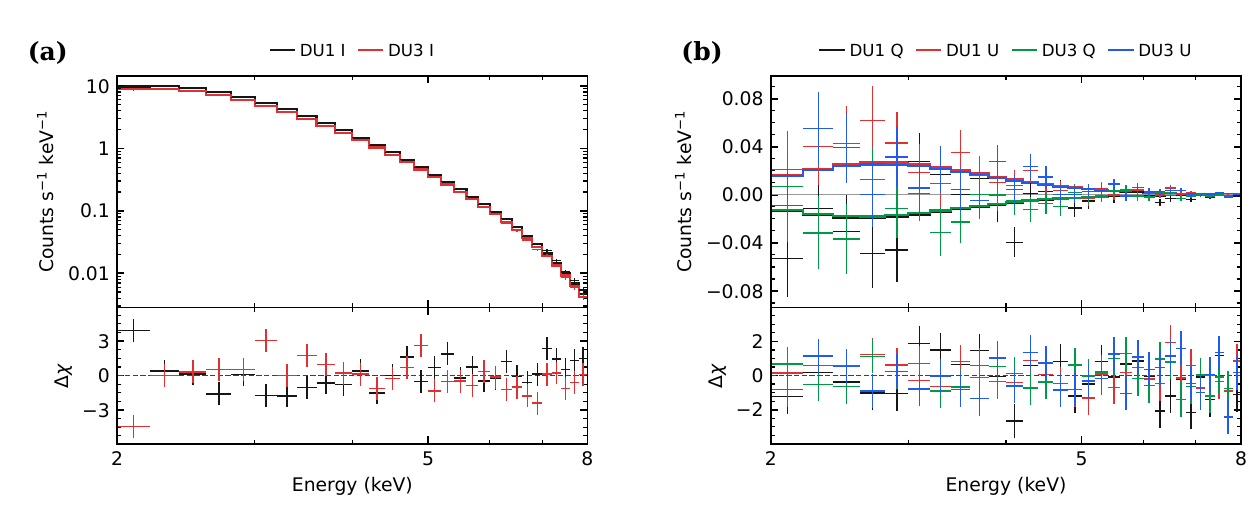}
    \caption{Response-folded Johannsen fit to the IXPE spectra of
    GRS~1739$-$278. Panel (a) shows Stokes $I$ for DU1 and DU3. Panel (b)
    shows Stokes $Q$ and $U$ for both detectors. The crosses indicate
    measurements with $1\sigma$ errors and bin widths, and the steps show
    the model. The lower panels show the residuals $(\mathrm{data}-
    \mathrm{model})/\sigma$ for each bin.}
    \label{fig:ixpe-residuals}
\end{figure*}

\begin{figure*}[tbp]
    \centering
        \includegraphics[width=0.5\linewidth]{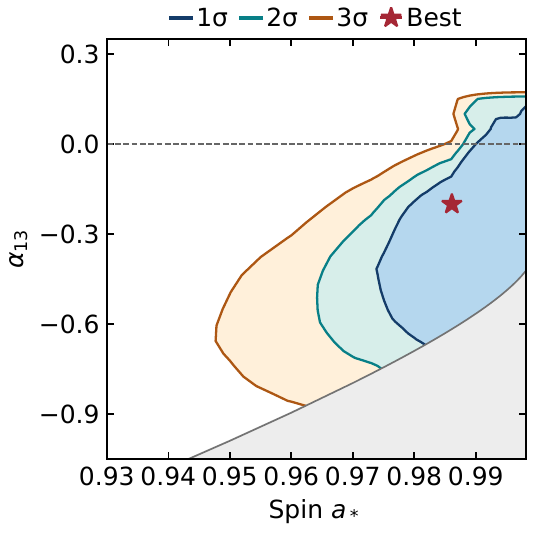}
    \caption{Joint constraints on spin and physical Johannsen deformation from the IXPE fit.
    The $1\sigma$, $2\sigma$,
    and $3\sigma$ contours correspond to $\Delta\chi^2=2.30$, $6.18$, and
    $11.83$ for two parameters, relative to $\chi^2_{\min}=207.866$.
    The star marks the best fit, the dashed line marks Kerr, and the shaded
    grey area lies outside the model domain. 
The scan stopped at the
    three-sweep limit before meeting the numerical convergence criterion.    }
    \label{fig:ixpe-contours}
\end{figure*}

In the Kerr limit, we obtain $a_*=0.9928$ and $i=55^{+5}_{-3}$~deg,
in agreement with the rapidly rotating, moderately inclined solution from
the \texttt{kynbbrr} fit to the same IXPE spectra. The projected position
angle is also consistent with their measurement. The inferred absorption
column does differ, with $N_{\rm H}\simeq3.55\times10^{22}\,\mathrm{cm}^{-2}$
in our fit and $2.20\times10^{22}\,\mathrm{cm}^{-2}$ in \citet{Zhao2026GRS1739}.
The albedo reaches its upper bound in both fits. The fits therefore prefer the largest allowed thermal returning contribution, which dominates the polarization in our model.
Figure~\ref{fig:ixpe-residuals} shows the response-folded Johannsen fit
and residuals for all three Stokes parameters.

Allowing $\alpha_{13}$ to vary shifts the best fit to $a_*=0.986$ and
$\alpha_{13}\simeq-0.2$. The joint contours in Fig.~\ref{fig:ixpe-contours}
extend to lower spin for negative $\alpha_{13}$, but the allowed
combinations remain concentrated at high spin across the scanned domain. The Kerr solution
lies within the nominal joint $1\sigma$ region, and freeing the deformation
lowers $\chi^2$ by only $0.18$ for one additional parameter. The negative
deformation interval reaches the model boundary before crossing the
one-parameter threshold. The result therefore supports rapid rotation
within the Johannsen family explored here, with a spin constraint that
depends on the allowed deformation. 

\section{Conclusion}\label{concl}

We extended \texttt{ziji} to compute direct and returning thermal Stokes
spectra in Kerr and Johannsen spacetimes. The Kerr benchmarks reproduce
the characteristic polarization minimum and angle swing associated with
the competition between the two emission components. Applied to the IXPE
spectra of GRS~1739$-$278, the model recovers the high spin and moderate
inclination previously inferred in Kerr. The high-spin inference persists
when $\alpha_{13}$ is allowed to vary, although negative deformations broaden
the range of allowed spins. The joint spin--deformation constraints remain
consistent with Kerr.
 
We note that these constraints rely on the assumptions of our model. The atmosphere is a pure electron-scattering medium with an energy-independent albedo, the distance and the color-correction factor are fixed, and the reflection component required by the broadband analysis of \citet{Zhao2026GRS1739} is not included. We plan to relax these assumptions and to include the NuSTAR data in future work.

\vspace{0.3cm}

{\bf Acknowledgments.}
This work was supported by the National Key R\&D Program of the Ministry of Science and Technology of China, Grant No.~2026YFE0110900, and by the National Natural Science Foundation of China (NSFC), Grant No.~W2531002 and Grant No.~W2642001. O.Y. also acknowledges support from the China Scholarship Council (CSC), Grant No.~2025GSP010439. O.Y., H.L. and C.B. are members of the International Team ``Maximizing the Potential of X-ray Polarimetric Data to Understand Accreting BHs'' (ISSI Team project \#25-649) at the International Space Science Institute (ISSI), Bern, Switzerland, and acknowledge support from ISSI during the meetings in Bern.

\appendix
\section{Additional Kerr benchmarks}\label{app:kerr}

\begin{figure*}
    \centering
    \includegraphics[width=0.9\linewidth]{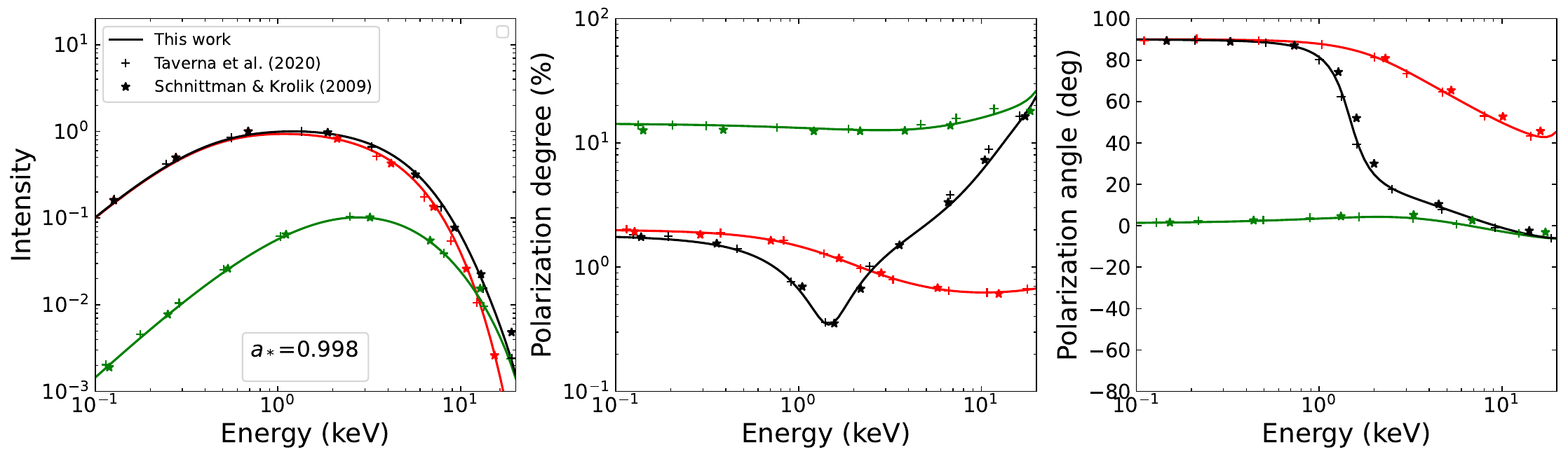}
    \includegraphics[width=0.9\linewidth]{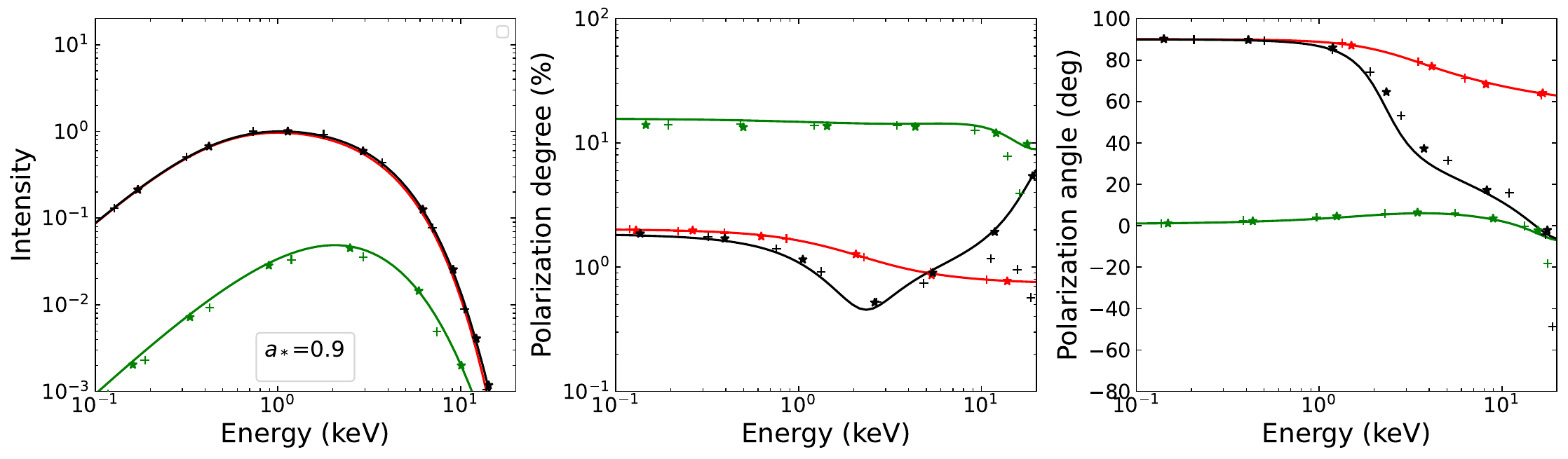}
    \includegraphics[width=0.9\linewidth]{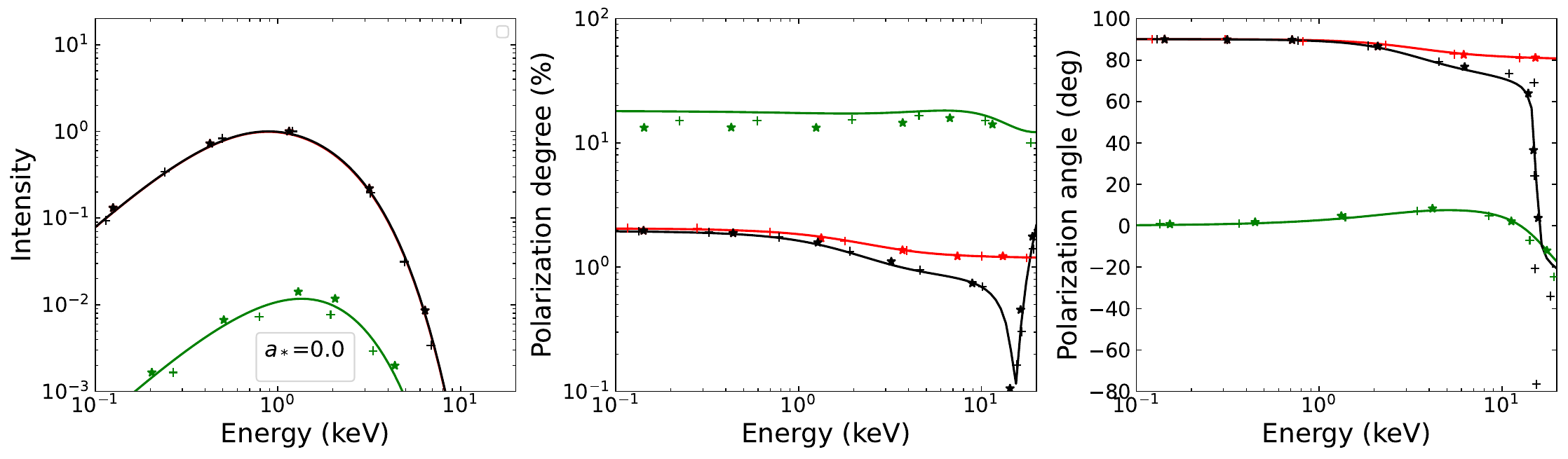}
    \caption{Kerr benchmark as in Fig.~\ref{fig:1} for $i=60^\circ$.}
    \label{fig:2}
\end{figure*}

\begin{figure*}
    \centering
    \includegraphics[width=0.9\linewidth]{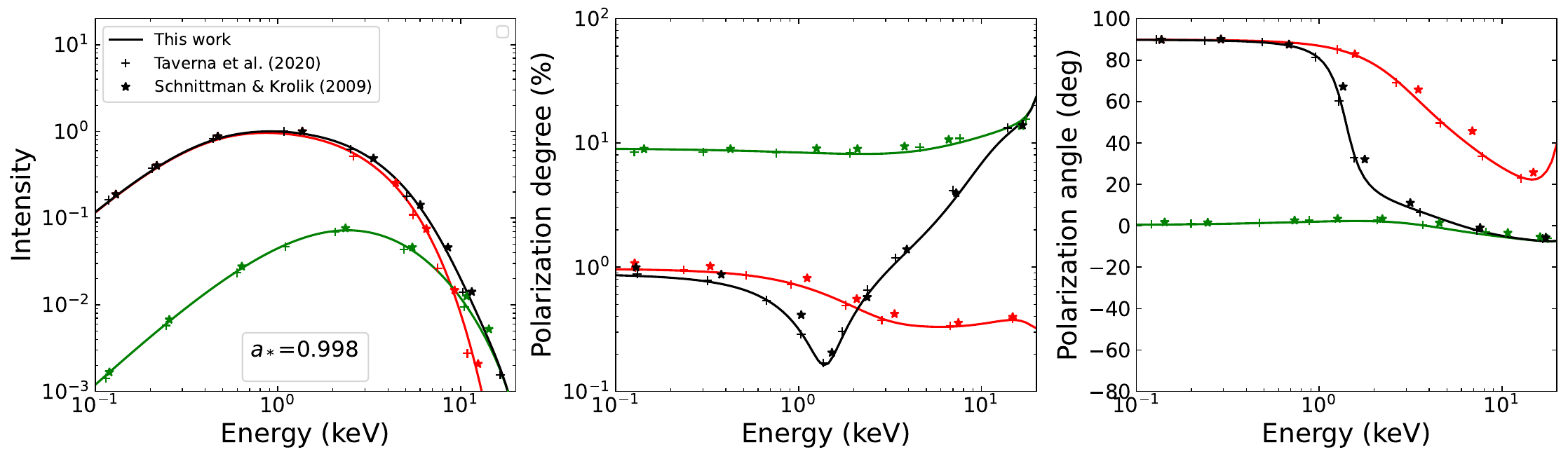}
    \includegraphics[width=0.9\linewidth]{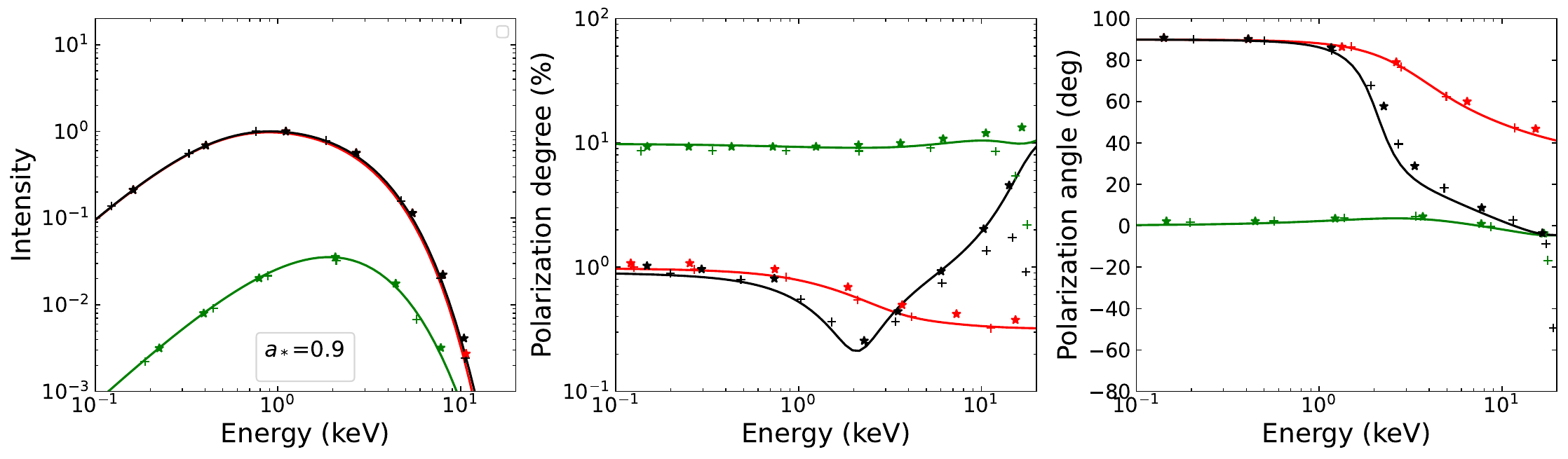}
    \includegraphics[width=0.9\linewidth]{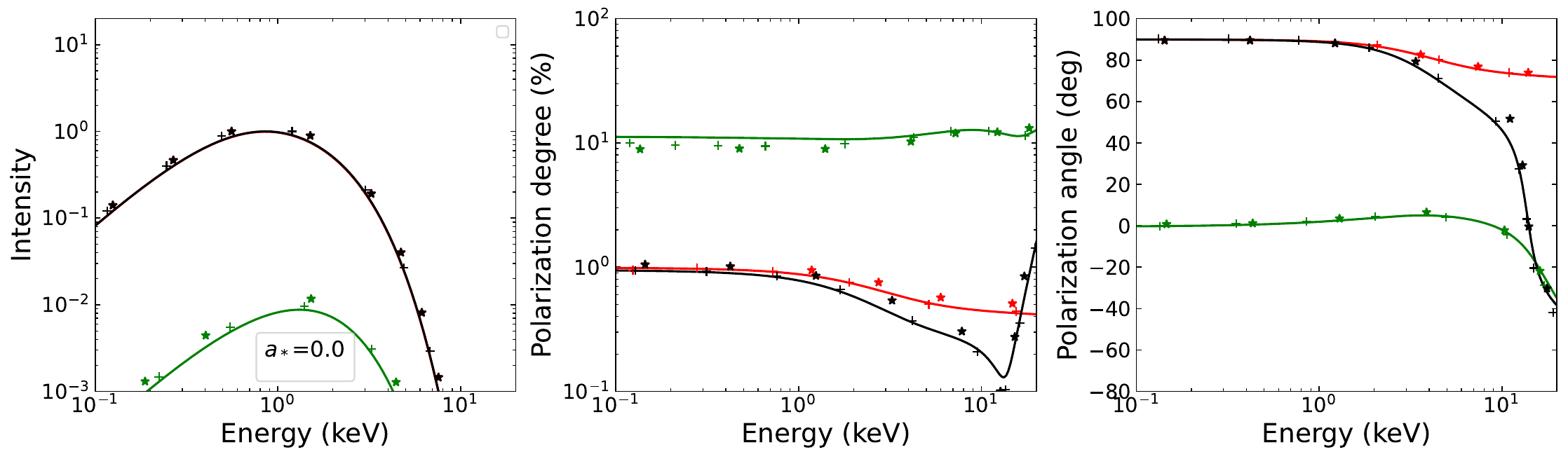}
    \caption{Kerr benchmark as in Fig.~\ref{fig:1} for $i=45^\circ$.}
    \label{fig:3}
\end{figure*}

Figures~\ref{fig:2} and \ref{fig:3} extend the comparison of
Fig.~\ref{fig:1} to lower inclinations.

\bibliography{references,lib}

\end{document}